\documentclass[%
 preprint, 
 amsmath,amssymb,
 aps, physrev,
]{revtex4-2}

\usepackage{graphicx}
\usepackage{dcolumn}
\usepackage{bm}
\usepackage{babel}
\begin{document}


\title{\textbf{Unbounded superradiance in string--inspired black holes}
}%

\author{Oskar Borgvall González}
\email[]{oskar.borgvall@tecnico.ulisboa.pt}
\altaffiliation{}
\affiliation{Centro de Astrofísica e Gravitação – CENTRA, Departamento de Física,
Instituto Superior Técnico – IST, Universidade de Lisboa – UL and
Instituto de Telecomunicações,
Avenida Rovisco Pais 1, 1049-001 Lisboa, Portugal}

\author{Filipe Moura}
\email[]{fmoura@lx.it.pt}
\affiliation{Departamento de Matemática, Escola de Tecnologias e Arquitetura,
ISCTE—Instituto Universitário de Lisboa and
Instituto de Telecomunicações,
Avenida das Forças Armadas, 1649-026 Lisboa, Portugal}

\date{\today}

\begin{abstract}
We investigate superradiant scattering around static, spherically symmetric black holes in Einstein--Gauss--Bonnet gravity coupled to Born--Infeld electrodynamics in four and higher dimensions. We use black hole perturbation theory in the test-field approximation for a charged, massive Klein-Gordon field.

The low-momentum behaviour of the absorption cross section is shown to depend qualitatively on spacetime dimension. In four dimensions, Born--Infeld electrodynamics modifies the horizon potential and extremal charge, opening a near-extremal region of unbounded superradiance that is absent for Reissner--Nordström black holes. In five dimensions, the inverse-square asymptotic potential produces parameter-dependent power laws, while Gauss--Bonnet and Born--Infeld corrections enlarge the region compatible with unbounded superradiance. In six and higher dimensions, the $\ell=0$ contribution generically dominates and diverges as the inverse momentum.
\end{abstract}

\maketitle

\section{Introduction}

Black holes provide a natural setting in which to investigate the interplay between gravity, field theory, and possible extensions of general relativity. In particular, wave propagation on black-hole backgrounds reveals phenomena that depend sensitively on both the near-horizon geometry and the asymptotic structure of the spacetime. One such phenomenon is superradiance, the amplification of waves through the extraction of energy from a black hole \cite{Brito_2020,Bekenstein_1998,PhysRevD.7.949}. For a static, electrically charged black hole, a scalar field of charge $q$ undergoes superradiant amplification when its frequency satisfies $0<\omega<q\Phi_H$, where $\Phi_H$ is the electrostatic potential difference between the horizon and infinity. In this regime, the reflected energy flux exceeds the incident flux.

General relativity is expected to arise as the low-energy limit of a more fundamental theory of quantum gravity. In string theory, the low-energy effective action can be organised as an expansion in the Regge slope parameter $\alpha'$, with higher-curvature terms appearing beyond the leading Einstein--Hilbert contribution \cite{ZWIEBACH1985315,CALLAN198678}. In dimensions greater than four, the Gauss--Bonnet invariant provides the leading nontrivial Lovelock extension of Einstein gravity while preserving second-order field equations \cite{lovelockGrav}. String theory also motivates nonlinear modifications to the electromagnetic sector: Born--Infeld electrodynamics describes the dynamics of slowly varying abelian gauge fields in open-string theory \cite{FRADKIN1985123}. Einstein--Gauss--Bonnet gravity coupled to Born--Infeld electrodynamics therefore provides a useful string-inspired framework for studying how modifications to gravity and electrodynamics affect charged black holes and their interaction with matter fields.

A particularly striking scattering phenomenon is \emph{unbounded superradiance}, in which the absorption cross section diverges to negative infinity as the momentum of an incident massive field approaches zero. 	Such behaviour has been identified for the Ay\'on-Beato--Garc\'ia regular black hole \cite{dePaula:2024xnd,de_Paula_2025}, motivating the investigation of whether it also occurs in black holes with string-inspired modifications.

In this work, we investigate the scattering of a charged, massive scalar field by static, spherically symmetric black holes in Einstein--Gauss--Bonnet gravity coupled to Born--Infeld electrodynamics \cite{Wiltshire:1988uq}. Working in the test-field approximation, we examine how the Gauss--Bonnet and Born--Infeld parameters modify the absorption cross section and determine the conditions under which its low-momentum divergence occurs within the superradiant regime. The modifications affect the horizon geometry and electrostatic potential, while the asymptotic gravitational and electromagnetic interactions govern the near-threshold scattering behaviour. We identify parameter regimes exhibiting unbounded superradiance, extending this phenomenon to a string-inspired family of charged black holes.

\section{String-inspired charged black-hole background}
\label{sec:black-hole-background}

We consider Einstein--Gauss--Bonnet gravity coupled to Born--Infeld
nonlinear electrodynamics. Neglecting the antisymmetric tensor field and
taking the dilaton to be constant, the action is \cite{Wiltshire:1988uq}
\begin{equation}
	S
	=
	\int d^d x\,\sqrt{g}
	\left[
	-\frac{R}{4}
	+\alpha \mathcal{L}_{\mathrm{GB}}
	+b^2
	\left(
	1-
	\sqrt{
		\det\left(
		\delta_{\mu}^{\nu}
		-\frac{1}{b}F_{\mu}^{\ \nu}
		\right)
	}
	\right)
	\right],
	\label{eq:EGBBI-action}
\end{equation}
where
\begin{equation}
	\mathcal{L}_{\mathrm{GB}}
	=
	R_{\mu\nu\rho\sigma}R^{\mu\nu\rho\sigma}
	-4R_{\mu\nu}R^{\mu\nu}
	+R^2
\end{equation}
is the Gauss--Bonnet invariant. The couplings $\alpha$ and $b$ have
dimensions $L^2$ and $L^{-1}$, respectively. In a particular string
compactification, these parameters would be determined by the string scale
and the compactification data \cite{ZWIEBACH1985315, CALLAN198678, FRADKIN1985123}. Here, we treat them as independent
phenomenological parameters.

The Born--Infeld sector reduces to Maxwell electrodynamics in the limit
$b\to\infty$. The Gauss--Bonnet term is dynamical only for $d>4$: in four
dimensions its integral is topological when it is not coupled to an
additional field  \cite{lovelockGrav}. It is convenient to define
\begin{equation}
	\widetilde{\alpha}
	=
	(d-3)(d-4)\alpha.
\end{equation}

The theory admits an asymptotically flat, static, spherically symmetric and
electrically charged black-hole solution of the form
\begin{equation}
	ds^2
	=
	-f(r)\,dt^2
	+\frac{dr^2}{f(r)}
	+r^2d\Omega_{d-2}^2,
	\label{eq:EGBBI-metric}
\end{equation}
where $d\Omega_{d-2}^2$ is the line element of the unit
$(d-2)$-sphere and \cite{Wiltshire:1988uq}
\begin{equation}
	f(r)
	=
	1-
	\frac{4M+2\mathcal{U}(r)}
	{
		r^{d-3}
		\left[
		1+
		\sqrt{
			1+
			\frac{
				16\widetilde{\alpha}
				\left[2M+\mathcal{U}(r)\right]
			}{
				r^{d-1}
			}
		}
		\right]
	}.
	\label{eq:EGBBI-metric-function}
\end{equation}
The contribution from the nonlinear electromagnetic field is encoded in
\begin{align}
	\mathcal{U}(r)
	=
	\frac{4Q^2}{(d-1)r^{d-3}}
	\Bigg[
	&\frac{1}
	{
		(d-2)
		\left(
		1+
		\sqrt{
			1+\frac{Q^2r^{4-2d}}{b^2}
		}
		\right)
	}
	\nonumber\\
	&-
	\frac{1}{d-3}
	{}_2F_1
	\left(
	\frac{1}{2},
	\frac{d-3}{2d-4};
	\frac{7-3d}{4-2d};
	-\frac{Q^2r^{4-2d}}{b^2}
	\right)
	\Bigg],
	\label{eq:U-function}
\end{align}
with ${}_2F_1$ denoting the Gauss hypergeometric function.

The parameters $M$ and $Q$ are related to the ADM mass
$\widetilde{M}$ and the physical electric charge $\widetilde{Q}$ through
\begin{equation}
	\widetilde{M}
	=
	\frac{(d-2)\mathcal{A}_{d-2}}{2}M,
	\qquad
	\widetilde{Q}
	=
	\mathcal{A}_{d-2}Q,
	\label{eq:physical-MQ}
\end{equation}
where
\begin{equation}
	\mathcal{A}_{d-2}
	=
	\frac{2\pi^{(d-1)/2}}
	{\Gamma\left(\frac{d-1}{2}\right)}
\end{equation}
is the area of the unit $(d-2)$-sphere.

In the gauge in which the electrostatic potential vanishes at spatial
infinity, the potential generated by the black hole is
\begin{equation}
	\Phi(r)
	=
	\frac{Q\,r^{3-d}}{d-3}
	{}_2F_1
	\left(
	\frac{1}{2},
	\frac{d-3}{2(d-2)};
	1+\frac{d-3}{2(d-2)};
	-\frac{Q^2r^{4-2d}}{b^2}
	\right).
	\label{eq:BI-potential}
\end{equation}
The event horizon $r_H$ is the largest positive root of
\begin{equation}
	f(r_H)=0, \label{Eq:HorFormula}
\end{equation}
and the corresponding horizon potential is
\begin{equation}
	\Phi_H\equiv\Phi(r_H).
	\label{eq:horizon-potential}
\end{equation}
This quantity determines the electrostatic threshold for charged
superradiant scattering.

Several limits provide useful checks of the solution. In the Maxwell limit,
the potential becomes the $d$-dimensional Coulomb potential,
\begin{equation}
	\lim_{b\to\infty}\Phi(r)
	=
	\frac{Q}{(d-3)r^{d-3}}.
	\label{eq:Coulomb-limit}
\end{equation}

Taking simultaneously the Einstein and Maxwell limits,
$\widetilde{\alpha}\to0$ and $b\to\infty$, gives
\begin{equation}
	f(r)
	\longrightarrow
	1-\frac{2M}{r^{d-3}}
	+\frac{2Q^2}
	{(d-2)(d-3)r^{2d-6}},
	\label{eq:RN-limit}
\end{equation}
which is the $d$-dimensional Reissner--Nordstr\"om metric function.

We restrict the parameters to configurations possessing a regular outer
event horizon. In particular, the argument of the square root in
Eq.~\eqref{eq:EGBBI-metric-function} must remain non-negative throughout
the exterior region. Moreover, we impose $Q<Q_{\mathrm{ext}}$ to ensure a regular solution. $Q_{\mathrm{ext}}$ is the charge corresponding to an extremal black hole, and is determined numerically for fixed $M$, $\Tilde{\alpha}$ and $b$ by solving $f(r_H)=f'(r_H)=0$.

\section{Black hole superradiance}\label{sec3}
We focus on the superradiant scattering of scalar waves off our modified-gravity black-hole solution. To do so, we use perturbation theory and numerical methods to compute the absorption cross section (ACS) in a variety of cases.
\subsection{Black hole perturbation theory}
We work on the test-field approximation, in
which a weak matter perturbation is evolved on a fixed black-hole
background and its backreaction on the metric and background matter
fields is neglected. We consider the perturbing field to be a charged
massive scalar obeying the Klein--Gordon equation
\begin{equation}
	(\nabla_\nu - i q A_\nu)(\nabla^\nu - i q A^\nu)\Psi - \mu^2 \Psi = 0,
	\label{KGEq}
\end{equation}
where $\nabla_\mu$ is the covariant derivative, $q$ is the charge of the field, $\mu$ is its mass, and $A_\mu$ is the electromagnetic vector potential. Since we consider only spherically symmetric and static solutions, $A_\mu=(-\Phi(r),0,0,\cdots,0)$.

As our black-hole solution is spherically symmetric, we can expand the equation of motion in spherical harmonics. Moreover, we consider monochromatic waves with angular frequency $\omega$. Under these assumptions, we use separation of variables to decompose the scalar-field perturbation $\Psi$ as
\begin{equation}
	\Psi =\sum_{\ell=0}^\infty \sum_m\frac{1}{r^{\frac{d-2}{2}}} e^{-i \omega t} u_{\omega,\ell}(r) Y_{\ell,m}(\Omega).
\end{equation}
Substituting this ansatz into Eq.~\ref{KGEq} yields a second-order ODE for the radial part,
\begin{equation}
	\left( \frac{d^2}{dr_{\star}^2} - V_{\omega,\ell}(r) \right) u_{\omega,\ell}(r) = 0,
	\label{SchEq}
\end{equation}
where $r_{\star}$ is the tortoise coordinate, defined through $dr_{\star} = dr / f(r)$, and $V_{\omega,\ell}(r)$ is an effective potential given by \cite{harmark2007greybodyfactorsddimensionalblack, PhysRevD.93.024028}
\begin{equation}
	V_{\omega,\ell}(r) =
	f(r)\left(
	\frac{(d-2)(d-4)}{4} \frac{f(r)}{r^2}
	+ \frac{d-2}{2r} \frac{df(r)}{dr}
	+ \frac{\ell(\ell+d-3)}{r^2}+\mu^2
	\right)
	- \left( \omega - q \Phi(r) \right)^2.
\end{equation}
Our problem then reduces to solving this second-order ODE with suitable boundary conditions at the horizon and at asymptotic infinity. Since the field has mass $\mu$, in order for asymptotically free waves we need $\omega>\mu$. At the horizon, we need to impose purely ingoing boundary conditions, as classically the horizon acts as a perfect one-way membrane. At asymptotic infinity, we have a superposition of incoming and outgoing waves. The boundary conditions are then given by
	\begin{equation}
		u_{\omega, \ell} (r)\sim
		\begin{cases}
			T_{\omega \ell} e^{-i \Tilde{\omega} r_{\star}}, &
			r_{\star} \rightarrow -\infty \quad (r \rightarrow r_H), \\[6pt]
			I_{\omega \ell} e^{-i k r_{\star}}
			+ R_{\omega \ell} e^{i k r_{\star}}, &
			r_{\star} \rightarrow +\infty \quad (r \rightarrow +\infty),
		\end{cases}
		\label{Eq:bndcondscattering}
	\end{equation}
	where $T_{\omega \ell}$, $I_{\omega \ell}$, and $R_{\omega \ell}$ are complex coefficients related to the transmission and reflection amplitudes, and
	\begin{equation}
		\tilde{\omega} = \omega - q \Phi_H,
		\qquad
		k = \sqrt{\omega^2 - \mu^2}.\label{kappaomegatilde}
	\end{equation}
	The amplification factor, which measures the amplification produced in superradiant scattering, is defined as
	\begin{equation}
		\mathcal{Z}_{\ell}(\omega)=\frac{|R_{\omega \ell}|^2}{|I_{\omega \ell}|^2}-1=-\frac{\Tilde{\omega}}{k}\frac{|T_{\omega \ell}|^2}{|I_{\omega \ell}|^2}.\label{Eq:AmpFact}
	\end{equation}
	The last equality follows from the relation
	\begin{equation}
		\frac{|R_{\omega \ell}|^2}{|I_{\omega \ell}|^2}+\frac{\Tilde{\omega}}{k}\frac{|T_{\omega \ell}|^2}{|I_{\omega \ell}|^2}=1,
	\end{equation}
	which can be derived by using the fact that the Wronskian of Eq.~\ref{SchEq} has the same value at the horizon and at asymptotic infinity. Since $k>0$, the amplification factor is positive whenever $\tilde{\omega}<0$, so the condition for superradiance is
	\begin{equation}
		\omega<q \Phi_H.\label{Eq:superradiantTHRSH}
	\end{equation}
	
	If a monochromatic plane wave interacts with the black hole, part of its flux is absorbed or amplified. To determine the ACS, we perform a partial-wave decomposition:
	\begin{equation}
		\sigma(\omega)=\sum_{\ell=0}^\infty \sigma_\ell(\omega),\label{Eq:ACS}
	\end{equation}
	where each partial contribution is \cite{VitorCardoso_2006}
	\begin{equation}
		\sigma_\ell(\omega)=-\frac{\pi^{(d-2)/2}(\ell+d-4)!(2\ell+d-3)}{\Gamma\!\left(\frac{d-2}{2}\right)\ell!} \frac{\mathcal{Z}_\ell(\omega)}{k^{d-2}}. \label{Eq:partACS}
	\end{equation}
	The ACS is negative in the superradiant regime, signalling the amplification of the scattered wave.

\subsection{Numerical methods}
Due to the complexity of the equations, we rely on numerical methods even at first order in perturbation theory. We use Mathematica's ODE solver \verb|NDSolve| to integrate Eq.~\ref{SchEq}, together with boundary conditions obtained from Eq.~\ref{Eq:bndcondscattering}.

\subsubsection{Boundary conditions at the horizon}\label{sec:BndCndHor}
As the horizon is a regular singular point of Eq.~\ref{SchEq}, we expand the solution as a Frobenius series,
\begin{align}
	u(r)&=\sum_{k=0}^\infty u_k (r-r_H)^{k+\gamma},\\
	f(r)&=\sum_{k=0}^\infty f_k (r-r_H)^k,\qquad f_k=\frac{1}{k!}\frac{d^k f}{dr^k}\bigg\rvert_{r=r_H},\\
	V(r)&=\sum_{k=0}^\infty V_k (r-r_H)^k,\qquad V_k=\frac{1}{k!}\frac{d^k V}{dr^k}\bigg\rvert_{r=r_H}.
\end{align}
Substituting this ansatz into the ODE, we solve for $u_k$ term by term in $(r-r_H)$. The constant $\gamma$ is determined from the leading-order term:
\begin{equation}
	\gamma=\frac{-i(\omega-q \Phi_H)}{f_1},
\end{equation}
where we have assumed a non-extremal black hole.

Setting $u_0=1$, we obtain a recurrence relation for all $u_k$ with $k\geq 1$:
\begin{equation}
	u_k=\frac{-1}{f_1^2k(k+2\gamma)}\sum_{m=0}^{k-1}\left[ (m+\gamma)\left( \gamma + \frac{k+m}{2}\right)F_{k-m}-V_{k-m}  \right] u_{m},
\end{equation}
where
\begin{equation}
	F_{k}=\sum_{m=0}^k f_{m+1}f_{k-m+1}.
\end{equation}

Once the coefficients $u_k$ have been determined, the boundary conditions are set at a location close to the horizon, $r=r_H+\epsilon$. Good numerical convergence is obtained for $\epsilon=10^{-4} M^{1/(d-3)}$. We choose the overall normalisation such that $u(r_H+\epsilon)=1$. The boundary conditions are therefore
\begin{align}
	u(r_H+\epsilon)&=1,\\
	u'(r_H+\epsilon)&=\frac{\sum_{k=0}^{N_{ord}}(k+\gamma)u_k \epsilon^{k+\gamma-1}}{\sum_{k=0}^{N_{ord}}u_k \epsilon^{k+\gamma}}.
\end{align}
$N_{ord}$ is the number of terms to be considered in the expansion, which we have set to $N_{ord}=7$.

\subsubsection{Boundary conditions at asymptotic infinity}\label{sec:BndCndInf}
A similar strategy is followed to set the boundary conditions at asymptotic infinity. In this case, the solution is assumed to take the form of the following asymptotic expansion:
\begin{align}
	u(r)&=e^{sr}r^\rho \sum_{k=0}^\infty \frac{u_k}{r^k},\\
	f(r)&=\sum_{k=0}^\infty \frac{f_k}{r^k},\\
	V(r)&=\sum_{k=0}^\infty \frac{V_k}{r^k}.
\end{align}
Plugging this ansatz into the ODE and solving order by order, we can determine the values of the coefficients $s$, $\rho$ and $u_k$.

The leading order yields
\begin{equation}
	s=\pm\sqrt{V_0}=\pm\sqrt{\mu^2-\omega^2}.
\end{equation}
For a real scattering
frequency $\omega>\mu$, one has
\begin{equation}
	s=\pm ik,
	\qquad
	k=\sqrt{\omega^2-\mu^2},
\end{equation}
where the plus and minus signs correspond to outgoing and incoming
waves, respectively.

The second order fixes $\rho$ as
\begin{equation}
	\rho=\frac{V_1}{2s}-sf_1.
\end{equation}
Finally, with $u_0=1$, the following recurrence relation is obtained for the coefficients $u_k$:
\begin{multline}
	u_k
	=
	\frac{1}{2sk}
	\sum_{m=0}^{k-1}
	\Bigg[
	s^2 F_{k-m+1}
	-
	V_{k-m+1}
	+
	s\left(
	2(\rho-m)F_{k-m}
	+
	G_{k-m}
	\right)
	+\\
	+(\rho-m)
	\left(
	(\rho-m-1)F_{k-m-1}
	+
	G_{k-m-1}
	\right)
	\Bigg]
	u_m ,
\end{multline}
where
\begin{equation}
	F_k=\sum_{m=0}^{k} f_m f_{k-m},
\end{equation}
\begin{equation}
	G_k=-\frac{k}{2}F_k.
\end{equation}
Again, we can rescale the solution so that $u(r_{\rm{Inf}})=1$. Hence, our boundary conditions at asymptotic infinity may be written as
\begin{align}
	u(r_{\rm{Inf}})&=1,\\
	u'(r_{\rm{Inf}})&=s+\frac{\rho}{r_{\rm{Inf}}}+\frac{\sum_{k=0}^{N_{ord}} -k r_{\rm{Inf}}^{-k-1} u_k}{\sum_{k=0}^{N_{ord}} r_{\rm{Inf}}^{-k}u_k},\label{Eq:BndCondInf}
\end{align}
where $r_{\mathrm{Inf}}$ is a large but finite radius. We choose $N_{\mathrm{ord}}=7$ and $r_{\mathrm{Inf}}=\max(200/\mu,50/\sqrt{\omega^2-\mu^2})$ to ensure good numerical convergence.

\subsubsection{Absorption cross section}
In order to compute the absorption cross section, we start by setting the boundary conditions at the horizon. We integrate outwards to a point sufficiently far from the black hole, $r_{\mathrm{Inf}}$. At that point, we expect the function to be a superposition of incoming and outgoing waves. Namely, if we denote by $\psi$ the solution found numerically at $r_{\mathrm{Inf}}$,
\begin{equation}
	\psi=I f_{\mathrm{In}}+R f_{\mathrm{Out}}.
\end{equation}
Our goal is now to compute the coefficients $I$ and $R$. The functions $f_{\mathrm{In}}$ and $f_{\mathrm{Out}}$ are determined from the boundary conditions computed in Eq.~\ref{Eq:BndCondInf} by choosing the appropriate values of $s$:
\begin{equation}
	s=\begin{cases}
		-i\sqrt{\omega^2-\mu^2},\qquad &\rightarrow f_{\mathrm{In}},\\
		i\sqrt{\omega^2-\mu^2}, \qquad &\rightarrow f_{\mathrm{Out}}.
	\end{cases}
\end{equation}

In order to determine $I$ and $R$, we compute the Wronskians involving $\psi$, $f_{\mathrm{Out}}$, and $f_{\mathrm{In}}$:
\begin{equation}
	\mathcal{W}[\psi,f_{\mathrm{Out}}]=(I f_{\mathrm{In}}+R f_{\mathrm{Out}})f'_{\mathrm{Out}}-(I f'_{\mathrm{In}}+R f'_{\mathrm{Out}})f_{\mathrm{Out}}=I \mathcal{W}[f_{\mathrm{In}}, f_{\mathrm{Out}}].
\end{equation}
\begin{equation}
	\mathcal{W}[f_{\mathrm{In}},\psi]=R \mathcal{W}[f_{\mathrm{In}}, f_{\mathrm{Out}}].
\end{equation}

The amplification factor, defined in Eq.~\ref{Eq:AmpFact}, is then given by
\begin{equation}
	\mathcal{Z}_l(\omega)=\frac{|\psi'f_{\mathrm{In}}-\psi f'_{\mathrm{In}}|^2}{|f'_{\mathrm{Out}}\psi-\psi'f_{\mathrm{Out}}|^2}-1,
\end{equation}
from which the ACS is determined using Eqs.~\ref{Eq:ACS} and~\ref{Eq:partACS}.

\section{Absorption and unbounded superradiance}\label{sec4}
As shown in \cite{dePaula:2024xnd, de_Paula_2025} for the Ay\'on-Beato--Garc\'ia regular black hole, deviations from the usual Einstein--Maxwell black holes may lead to new behaviours in the absorption or superradiant amplification of charged massive scalar fields. These differences are encoded in the absorption cross section, defined in Eqs.~\ref{Eq:ACS} and~\ref{Eq:partACS}. Our goal is to compute the ACS for a variety of cases and compare the results with those obtained for regular black holes and the Reissner--Nordstr\"om solution.

\subsection{High-frequency approximation}
We start our discussion by considering the regime of high frequencies and short wavelengths. In this case, the dynamics can be reduced to those of a charged and massive point particle \cite{dePaula:2024xnd}, whose Lagrangian is
\begin{equation}
	\mathcal{L}=\frac{1}{2}g_{\mu\nu}\dot{x}^\mu\dot{x}^\nu+\frac{q}{m_p}A_\mu \dot{x}^\mu,
\end{equation}
with conserved quantities
\begin{equation}
	E=-m_p\frac{\partial\mathcal{L}}{\partial \dot{t}}=m_p f(r)\dot{t}+q\Phi(r),
\end{equation}
\begin{equation}
	L=m_p\frac{\partial\mathcal{L}}{\partial \dot{\phi}}=m_p r^2\dot{\phi}.
\end{equation}
These two quantities may be related to the wave parameters as $E\leftrightarrow\omega$, $L^2\leftrightarrow \ell(\ell+d-3)$ and $\mu\leftrightarrow m_p$ in the semiclassical limit.

The charged-particle worldline satisfies the timelike normalisation condition,
\begin{equation}
	-f(r)\dot{t}^2+\frac{\dot{r}^2}{f(r)}+r^2\dot{\phi}^2=-1.
\end{equation}
Substituting the expressions for $E$ and $L$, we obtain
\begin{equation}
	m_p^2 \dot{r}^2=(E-q\Phi(r))^2-f(r)\left( m_p^2+\frac{L^2}{r^2} \right).\label{Eq:rtrajectory}
\end{equation}

Our goal is to determine which trajectories scatter off the black hole and which are captured by it. For circular orbits, the critical radius $r_C$ determines the unstable circular orbit separating captured and scattered trajectories. It is determined by the conditions
\begin{equation}
	\dot{r}=0,\qquad \ddot{r}=0.
\end{equation}
Imposing the first condition on Eq.~\ref{Eq:rtrajectory} yields the critical angular momentum
\begin{equation}
	L_C^2=r_C^2\left[ \frac{(E-q \Phi(r_C))^2}{f(r_C)}-m_p^2 \right].
\end{equation}
Substituting this result back into Eq.~\ref{Eq:rtrajectory} and imposing the second condition, we obtain
\begin{equation}
	-2m_p^2f(r_C)^2+2f(r_C)(E-q\Phi(r_C))(E-q\Phi(r_C)-qr_C\Phi'(r_C))-r_C(E-q\Phi(r_C))^2f'(r_C)=0.
\end{equation}
Solving this equation numerically yields the critical radius $r_C$ of the unstable circular orbit separating capture from scattering. In the limit $m_p=q=0$, this radius defines the photon sphere of the black hole.

To relate this critical radius for circular trajectories to incoming particles, we introduce the impact parameter $b_{\mathrm{Imp}}$. At infinity, $\Phi\to0$ and $f\to1$, so the momentum is $p_\infty=\sqrt{E^2-m_p^2}$ and the impact parameter is
\begin{equation}
	b_{\mathrm{Imp}}=\frac{L}{p_\infty}=\frac{L}{\sqrt{E^2-m_p^2}}.
\end{equation}
The critical impact parameter is found by substituting the expression for the critical angular momentum:
\begin{equation}
	b_C^2=\frac{L_C^2}{E^2-m_p^2}=\frac{r_C^2\left[(E-q\Phi(r_C))^2-m_p^2f(r_C)\right]}{(E^2-m_p^2)f(r_C)}.
\end{equation}
The high-frequency cross section is then computed as
\begin{equation}
	\sigma_{GCS}=\frac{\pi^{(d-2)/2}}{\Gamma(d/2)} b_C^{(d-2)}.
\end{equation}
This geometric cross section provides a physical interpretation of the leading absorption behaviour and serves as an independent benchmark for the numerical results.

\subsection{Unbounded superradiance and parameter space}\label{UnbSupPS}
A newly identified phenomenon in the superradiant behaviour of the ABG regular black hole is \textit{unbounded superradiance} \cite{dePaula:2024xnd}. This refers to the behaviour of the ACS in the low-momentum limit, corresponding to $\omega\to\mu^+$. As defined in Eq.~\ref{Eq:partACS}, the partial ACS behaves as
\begin{equation}
	\sigma_\ell(\omega)\propto-\frac{\mathcal{Z}_\ell(\omega)}{k^{d-2}}
	=-\frac{\mathcal{Z}_\ell(\omega)}
	{(\omega^2-\mu^2)^{(d-2)/2}}.
\end{equation}
The behaviour of $\sigma_\ell(\omega)$ in the $\omega\to\mu^+$ limit is determined by how $\mathcal{Z}_\ell(\omega)$ scales relative to $k^{d-2}$: the ACS is bounded if $|\mathcal{Z}_\ell|$ vanishes at least as rapidly as $k^{d-2}$, and unbounded if it vanishes more slowly or approaches a nonzero limit. Combining this with the sign of the ACS, we obtain four possibilities:
\begin{itemize}
	\item \textbf{Bounded absorption:} $0\leq\lim_{\omega\to\mu^+}\sigma_\ell(\omega)<+\infty$,
	\item \textbf{Bounded superradiance:} $-\infty<\lim_{\omega\to\mu^+}\sigma_\ell(\omega)\leq0$,
	\item \textbf{Unbounded absorption:} $\lim_{\omega\to\mu^+}\sigma_\ell(\omega)=+\infty$,
	\item \textbf{Unbounded superradiance:} $\lim_{\omega\to\mu^+}\sigma_\ell(\omega)=-\infty$.
\end{itemize}
Away from the bounded–unbounded separatrix, a bounded cross section generally tends to zero. On the separatrix, it may instead approach a finite nonzero constant.

We can divide parameter space into four regions corresponding to these regimes, depending on the masses and charges of the black hole and scalar field. The separatrix between absorption and superradiance is given by the superradiant threshold in Eq.~\ref{Eq:superradiantTHRSH}, which in this limit is found to correspond to
\begin{equation}
	\mu=q \Phi_H.
\end{equation}
The sign of the ACS in the low-momentum limit is therefore determined by the near-horizon dynamics.

The distinction between bounded and unbounded regimes is determined by the far-field behaviour of the effective potential $V_{\omega,\ell}(r)$. In regions where $V_{\omega,\ell}(r)<0$, the solution is propagative and oscillatory. By contrast, when $V_{\omega,\ell}(r)>0$, the solution is evanescent and decays. In the limit $\omega\to\mu^+$, the potential approaches zero in the far-field region. Therefore, to determine whether the solution is propagative or evanescent in this limit, we may expand the potential in inverse powers of $r$. We give the expansion for $d=4$, $d=5$, and general $d>5$:
\begin{itemize}
	\item \textbf{$d=4$:}
	\begin{equation}
		V(r)=2\mu\frac{q Q-\mu M}{r}+\mathcal{O}(r^{-2}).
	\end{equation}
	\item \textbf{$d=5$:}
	\begin{equation}
		V(r)=\frac{3/4+qQ\mu-2M\mu^2+\ell(\ell+2)}{r^2}+\mathcal{O}(r^{-3}).
	\end{equation}
	\item \textbf{$d>5$:}
	\begin{equation}
		V(r)=\frac{\frac14(d-2)(d-4)+\ell(\ell+d-3)}{r^2}+\mathcal{O}(r^{3-d}).
	\end{equation}
\end{itemize}
The result of this expansion depends on the number of spacetime dimensions, so we must treat each case separately.
\subsubsection{Four dimensions}
Taking into account the expansion of the potential, we write the ODE for the large-$r$ regime as
\begin{equation}
	u''+\left(k^2-\frac{a}{r}\right)u=0,
\end{equation}
where $k^2=\omega^2-\mu^2$ and $a=2\mu(qQ-M\mu)$. We assume that this approximation is sufficiently accurate for $r>R$, for some $R$. If $a>0$, there is a turning point at $r=a/k^2$, with a corresponding classically forbidden region. We estimate the effect of this barrier using a WKB approximation, $u\sim e^{S(r)}$. The barrier action is
\begin{equation}
	S=\int_R^{a/k^2}\sqrt{\frac{a}{r}-k^2}dr=-\sqrt{R(a-k^2R)}+\frac{a\arccos\left( k\sqrt{\frac{R}{a}} \right)}{k}\sim\frac{a\pi}{2k}+\mathcal{O}(1).
\end{equation}	
In the final step, we have expanded around $k=0$, corresponding to the low-momentum limit. The transmitted flux is then estimated by
\begin{equation}
	|\Gamma(\omega)|\sim e^{-2S}=e^{-a\pi/k}.
\end{equation}
Using the definition of the ACS in Eq.~\ref{Eq:partACS}, together with the relation $\mathcal{Z}(\omega)=-\Gamma(\omega)$, we can estimate its behaviour at small $k$ as
\begin{equation}
	\sigma\sim\text{sign}(\omega-q \Phi_H)\frac{e^{-\pi a/k}}{k^2},
\end{equation}
which is exponentially suppressed in the $k\to0$ limit.

For $a<0$, there is no asymptotic Coulomb barrier and no turning points. The ACS is
therefore expected to belong generically to the unbounded class.

\subsubsection{Higher dimensions}
In dimensions $d\geq5$, the large-$r$ ODE takes the form
\begin{equation}
	u''+\left(k^2-\frac{a}{r^2}\right)u=0,\label{eq:ODEHD}
\end{equation}
where now $a=3/4+qQ\mu-2M\mu^2+l(l+2)$ in five dimensions or $a=\frac14(d-2)(d-4)+\ell(\ell+d-3)$ in dimensions six and higher.

Directly applying the WKB approximation used in the four-dimensional case to Eq.~\ref{eq:ODEHD} is problematic. The first-order WKB approximation for an ODE of the form $u''(x)-\kappa(x)u(x)=0$ is based on the ansatz $u\sim e^{S(x)}$, which yields a Riccati equation for $S(x)$:
\begin{equation}
	S''(x)+\left(S'(x)\right)^2-\kappa(x)=0.
\end{equation}
Then, one usually neglects $S''(x)$, assuming $|S''(x)|\ll (S'(x))^2$, resulting in
\begin{equation}
	S'(x)\approx\pm\sqrt{\kappa(x)}, \Rightarrow S(x)\approx\int\sqrt{\kappa(x)}dx.
\end{equation}
We must, however, check the consistency of this approximation, which holds if $|\kappa'|/\kappa^{3/2}\ll 1$. In our case, since $\kappa=a/r^2-k^2$,
\begin{equation}
	\frac{|\kappa'|}{\kappa^{3/2}}=\frac{2a}{r^3(a/r^2-k^2)^{3/2}}.
\end{equation}
In the low-momentum limit ($k\to 0$), $|\kappa'|/\kappa^{3/2}$ approaches $2/\sqrt{a}\sim\mathcal{O}(1)$, so the WKB approximation fails.

This problem can be addressed by the change of variables $r\mapsto e^x$ and $u(r)\mapsto \sqrt r\,v(\ln r)=e^{x/2}v(x)$ \cite{langer1937}, which yields the ODE
\begin{equation}
	v''(x)+\left( k^2e^{2x}-\left(a+\frac 1 4\right) \right)v(x)=0.
\end{equation}
The consistency relation is now
\begin{equation}
	1\gg\frac{16e^{2x}k^2}{(1+4a-4e^{2x}k^2)^{3/2}}\approx\frac {16 k^2 e^{2 x}} {(4 a + 1)^{3/2}}+\mathcal{O}(k^4),
\end{equation}
which holds in our limit $k\to0$ for a fixed $x$.

The turning point in these variables is located at
\begin{equation}
	x_t=\ln\frac{\sqrt{a+1/4}}{k},
\end{equation}
for which we need $a>-1/4$. If $a<-1/4$, there is no inverse-square barrier and the cross section remains in the unbounded class.

If we define
\begin{equation}
	\nu=\sqrt{a+\frac14},
\end{equation}
the forbidden region corresponds to $x<x_t$, and the corresponding barrier action is
\begin{equation}
	S=\int_{\ln R}^{x_t}\sqrt{\nu^2-k^2e^{2x}}\,dx,
\end{equation}
where we assume that $R$ is fixed and $kR<\nu$. Introducing
\begin{equation}
	y=\frac{ke^x}{\nu},
\end{equation}
we obtain
\begin{equation}
	S=\nu\int_{kR/\nu}^{1}\frac{\sqrt{1-y^2}}{y}\,dy.
\end{equation}
The integral can be evaluated explicitly, yielding
\begin{equation}
	S=-\sqrt{\nu^2-k^2R^2}
	+\nu\ln\left(
	\frac{\nu+\sqrt{\nu^2-k^2R^2}}{kR}
	\right).
\end{equation}
Expanding this expression in the low-momentum limit gives
\begin{equation}
	S=\nu\ln\left(\frac{2\nu}{kR}\right)-\nu
	+\mathcal{O}(k^2R^2).
\end{equation}
Consequently, in contrast with the four-dimensional case, the action diverges only logarithmically as $k\to0$. The magnitude of the transmission factor therefore behaves as
\begin{equation}
	|\Gamma_l(\omega)|\sim e^{-2S}
	\sim(kR)^{2\nu},
	\qquad
	\nu=\sqrt{a+\frac14}.
\end{equation}
Here, we assume that the inner boundary condition has a regular $k\to0$ limit and that $\mu-q\Phi_H\neq0$.

Since the partial absorption cross section in $d$ spacetime dimensions contains a factor $k^{-(d-2)}$, its leading behaviour is therefore
\begin{equation}
	\sigma_l\sim
	\text{sign}(\omega-q\Phi_H)
	k^{2\nu-(d-2)}.
	\label{eq:HDACSscaling}
\end{equation}
Hence, the inverse-square barrier does not produce the exponential suppression found in four dimensions. Instead, it produces a power law suppression whose exponent is determined by $\nu=\sqrt{a+1/4}$. In particular,
\begin{equation}
	\begin{aligned}
		2\nu>d-2
		&\quad\Rightarrow\quad \sigma_\ell\to0,\\
		2\nu=d-2
		&\quad\Rightarrow\quad \sigma_\ell\to\text{constant},\\
		2\nu<d-2
		&\quad\Rightarrow\quad |\sigma_\ell|\to\infty.
	\end{aligned}
\end{equation}

In five dimensions, the exponent coefficient is
\begin{equation}
	\nu^2
	=(\ell+1)^2+qQ\mu-2M\mu^2. \label{Eq:DefNu}
\end{equation}
Provided that
\begin{equation}
	(\ell+1)^2+qQ\mu-2M\mu^2>0,
\end{equation}
the corresponding behaviour of the partial cross section is
\begin{equation}
	\sigma_\ell\sim
	\text{sign}(\omega-q\Phi_H)
	k^{2\sqrt{(\ell+1)^2+qQ\mu-2M\mu^2}-3}.\label{Eq:ACSPL5d}
\end{equation}
It follows that
\begin{equation}
	\begin{aligned}
		(\ell+1)^2+qQ\mu-2M\mu^2<\frac94
		&\quad\Rightarrow\quad |\sigma_\ell|\to\infty,\\
		(\ell+1)^2+qQ\mu-2M\mu^2=\frac94
		&\quad\Rightarrow\quad \sigma_\ell\to\text{constant},\\
		(\ell+1)^2+qQ\mu-2M\mu^2>\frac94
		&\quad\Rightarrow\quad \sigma_\ell\to0.
	\end{aligned}\label{Eq:5dACSConditions}
\end{equation}

If $(\ell+1)^2+qQ\mu-2M\mu^2<0$, there is no real inverse-square barrier. The mode is therefore
expected generically to remain in the unbounded class. If
$|\mathcal Z_\ell|$ approaches a finite nonzero limit, the corresponding
partial ACS behaves as
\begin{equation}
	|\sigma_\ell|\sim k^{-3}.
\end{equation}
Our numerical results are consistent with this behaviour for the
configurations considered.

For $d\geq6$, we have
\begin{equation}
	\nu^2
	=a+\frac14
	=\frac{(d-2)(d-4)+1}{4}+\ell(\ell+d-3).
\end{equation}
Using
\begin{equation}
	(d-2)(d-4)+1=(d-3)^2,
\end{equation}
we can write this as
\begin{equation}
	\nu^2
	=\frac{(d-3)^2}{4}+\ell(\ell+d-3)
	=\left(\ell+\frac{d-3}{2}\right)^2.
\end{equation}
Thus,
\begin{equation}
	\nu=\ell+\frac{d-3}{2},
\end{equation}
and the transmission factor behaves as
\begin{equation}
	|\Gamma_\ell|\sim k^{2\ell+d-3}.
\end{equation}
Substituting this result into Eq.~\ref{eq:HDACSscaling}, we find
\begin{equation}
	\sigma_\ell\sim
	\text{sign}(\omega-q\Phi_H)
	k^{2\ell-1},
	\qquad d\geq6.
\end{equation}
Therefore, the $\ell=0$ contribution behaves as
\begin{equation}
	\sigma_0\sim
	\text{sign}(\omega-q\Phi_H)\frac{1}{k},
\end{equation}
and is divergent in the limit $k\to0$. On the other hand, all the modes with $\ell\geq1$ vanish in this limit as
\begin{equation}
	\sigma_\ell\sim k^{2\ell-1}.\label{Eq:ACSPL6d}
\end{equation}
The total cross section is consequently dominated by the $\ell=0$ mode and generically diverges as $1/k$.

Table~\ref{Tab:CondUnbSup} summarises the conditions for an
unbounded cross section in different dimensions.
\begin{table}
	\centering
	\caption{Conditions for an unbounded ACS in different dimensions.}\label{Tab:CondUnbSup}
	\begin{tabular}{|c|c|}
		\hline
		\textbf{Dimension} & \textbf{Condition for unbounded ACS} \\
		\hline
		4 & $qQ<\mu M$ \\
		\hline
		5 & $(\ell+1)^2+qQ\mu-2M\mu^2<\frac94$ \\
		\hline
		>5 & Always unbounded for $\ell=0$, bounded otherwise \\
		\hline
	\end{tabular}
\end{table}
Together with the threshold condition for superradiance, $\mu<q\Phi_H$, we can produce parameter-space plots for each case. It is important to note that modifications to either the electromagnetic or gravitational sector of the action affect only the superradiant threshold, not the bounded--unbounded separatrix. This is because we expect that the far-field expansions recover the classical Coulomb and Newtonian tails.

\subsection{Four dimensions: Born--Infeld NED}
\begin{figure}
	\centering
	\includegraphics[width=0.6\linewidth]{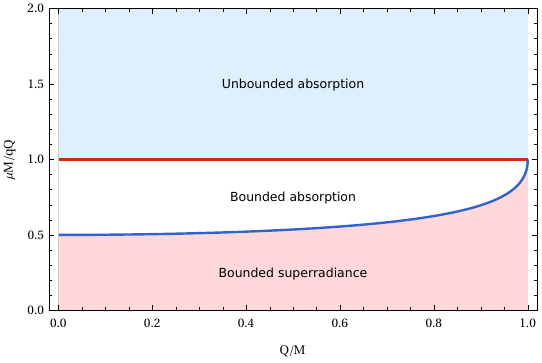}
	\caption{Parameter space for the classical Reissner--Nordstr\"om black hole in four dimensions. The separatrices between the different regions coincide only in the extremal limit ($Q=M$). Hence, no unbounded superradiant regime is present in the classical four-dimensional case.}
	\label{fig:4drnparamspace}
\end{figure}

In four dimensions, the parameter space of the Reissner--Nordstr\"om solution does not contain an unbounded superradiant regime \cite{dePaula:2024xnd}. This can be shown analytically, since the condition for superradiance is
\begin{equation}
	\mu < q \Phi_H=q\frac{Q}{r_H},
	\qquad
	r_H=M+\sqrt{M^2-Q^2}\ge M
	\Longrightarrow \frac{\mu M}{q Q}<\frac{M}{r_H}\leq 1,
\end{equation}
while the condition for an unbounded cross section is
\begin{equation}
	\frac{\mu M}{q Q}>1.\label{Eq:CondUnbACS}
\end{equation}
The parameter space for the Reissner--Nordstr\"om solution is shown in Fig.~\ref{fig:4drnparamspace}. The authors of \cite{de_Paula_2025, Hod:2025hzr} show that this regime is also absent for the Dymnikova \cite{Irina_Dymnikova_2004} and Balart--Vagenas \cite{2014PhRvD..90l4045B} regular black holes.

\begin{figure}
	\centering
	\begin{tabular}{@{}c@{}c@{}}
		\includegraphics[width=0.5\textwidth]{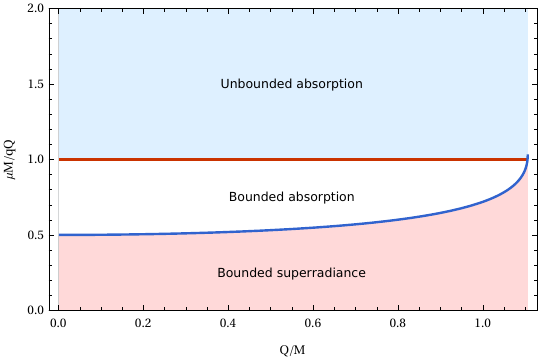}
		&
		\includegraphics[width=0.5\textwidth]{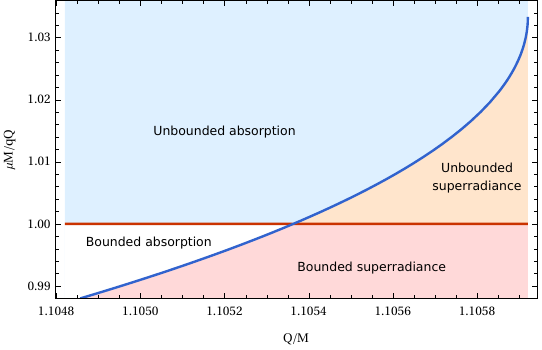}
	\end{tabular}
	\caption{Parameter space of a Born--Infeld-modified black hole ($bM=0.5$ in this example) in four dimensions. and a detailed view of the unbounded-superradiance region. Owing to the modified potential, an unbounded superradiant region appears close to the extremal charge of the black hole.}
	\label{fig:4DParamSpace}
\end{figure}

We now introduce Born--Infeld NED. This has two relevant effects on superradiant behaviour: it modifies the electrostatic potential and increases the extremal charge allowed for the black hole. These two effects modify the curve $\mu=q\Phi_H$. As shown in Fig.~\ref{fig:4DParamSpace}, these changes allow an unbounded superradiant region close to the extremal charge of the black hole.

\begin{figure}
	\centering
	\begin{tabular}{@{}c@{}c@{}}
		\includegraphics[width=0.45\textwidth]{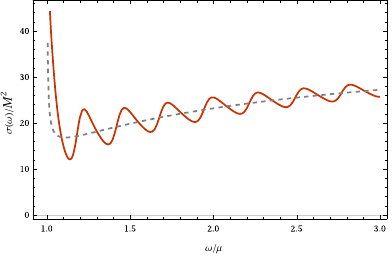}
		&
		\includegraphics[width=0.55\textwidth]{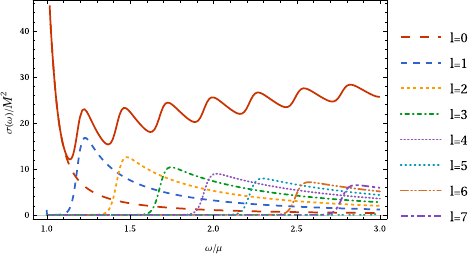}
	\end{tabular}
	\centering
	\caption{Example of the ACS in four dimensions. The parameters are $bM=0.5$, $Q=1.1M$, $\mu M=1$, and $\mu M/qQ=1.1$, corresponding to an unbounded-absorption regime. On the left, we compare the numerically obtained ACS with the GCS from the high-frequency approximation (dashed line). On the right, we decompose the ACS into its partial-wave components to show how each $\ell$ mode contributes to the total ACS.}
	\label{Fig:ACSUnbAbs}
\end{figure}

\begin{figure}
	\centering
	\begin{tabular}{@{}c@{}c@{}}
		\includegraphics[width=0.5\textwidth]{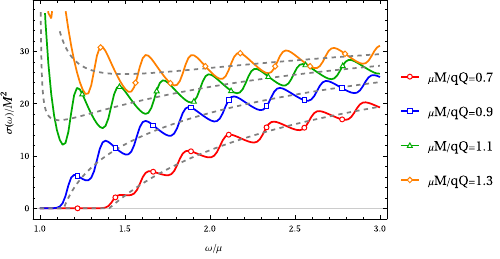}
		&
		\includegraphics[width=0.5\textwidth]{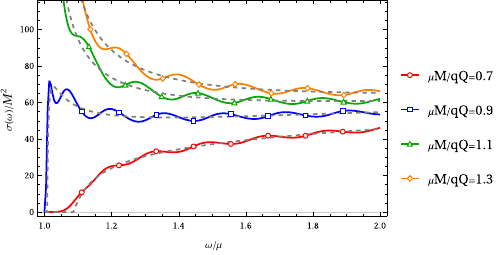}
	\end{tabular}
	\caption{Dependence of the ACS and GCS (dashed lines) on $\mu M/qQ$ for different values of $Q/M$ (left: $Q/M=1.1$; right: $Q/M=0.6$) in four dimensions. $bM=0.5$ in both cases.}
	\label{fig:4dACSdependance}
\end{figure}

\begin{figure}
	\centering
	\begin{tabular}{@{}c@{}c@{}}
		\includegraphics[width=0.45\textwidth]{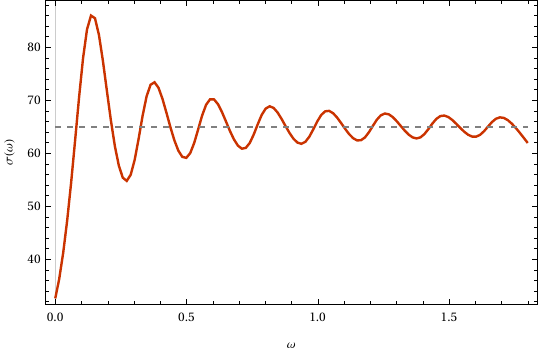}
		&
		\includegraphics[width=0.55\textwidth]{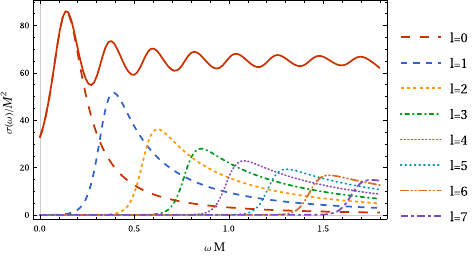}
	\end{tabular}
	\caption{ACS for an uncharged, massless scalar field. The parameters are $bM=0.5$, $Q=0.8M$. According to the universality of the low-energy ACS \cite{Das:1996we, Moura:2011rr}, the $\omega\to 0$ limit tends to the area of the black hole, which in this case is $A_H=4\pi r_H^2\approx 32.54 M^2$, with $r_H$ the horizon radius determined numerically from Eq.~\ref{Eq:HorFormula}.}
	\label{fig:4dnomu}
\end{figure}

In Fig.~\ref{Fig:ACSUnbAbs}, we show an example of the ACS for a mode in the unbounded-absorption regime. Since there is no superradiance in this case, the cross section remains positive for all $\omega>\mu$. We compare the numerically determined ACS with the GCS as an independent check of the results. The ACS oscillates around the values predicted by the high-frequency approximation, except in the low-momentum limit. We also show how these oscillations arise from the different $\ell$ modes, which become prevalent at different angular frequencies. The dependence of the ACS on $\mu M/qQ$ and $Q/M$ is depicted in Fig.~\ref{fig:4dACSdependance}. The ACS tends to increase with $\mu M/qQ$, so, for fixed $\mu M$ and $Q/M$, it is larger for smaller values of $qQ$. This stems from weaker electromagnetic repulsion between the wave and the charged black hole \cite{dePaula:2024xnd}. In the case of a massless, uncharged scalar field, the low-momentum limit is universal \cite{Das:1996we, Moura:2011rr}, equal to the area of the black hole. This is tested for our solution in Fig.~\ref{fig:4dnomu}.

\begin{figure}
	\centering
	\begin{tabular}{@{}c@{}c@{}}
		\includegraphics[width=0.475\textwidth]{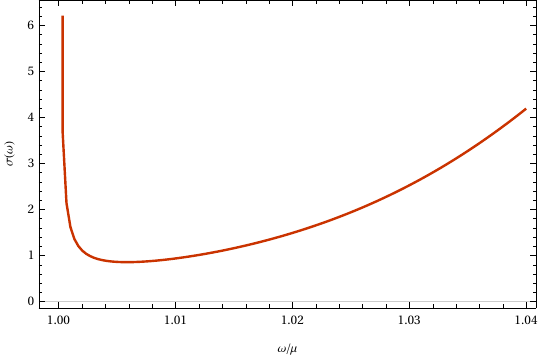}
		&
		\includegraphics[width=0.525\textwidth]{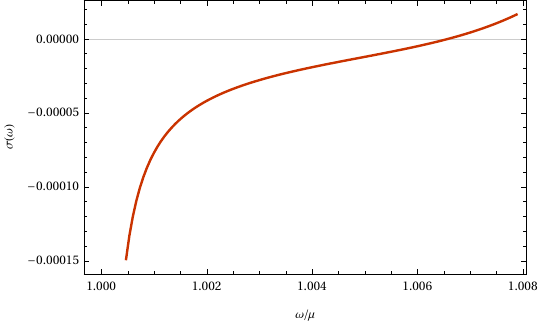}\\
		\includegraphics[width=0.475\textwidth]{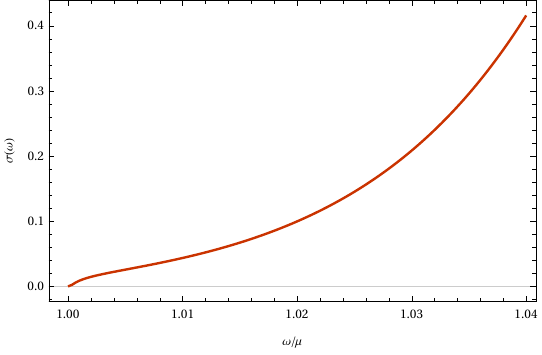}
		&
		\includegraphics[width=0.525\textwidth]{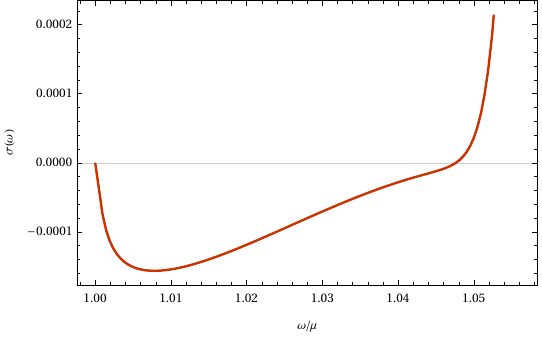}
	\end{tabular}
	\caption{Examples of each regime in four dimensions (top left: unbounded absorption; top right: unbounded superradiance; bottom left: bounded absorption; bottom right: bounded superradiance). We set $bM=0.5$ and $\mu M=1$ throughout. For the bounded cases, $\mu M/qQ=0.98$, whereas for the unbounded cases, $\mu M/qQ=1.02$, as prescribed by Eq.~\ref{Eq:CondUnbACS}. Moreover, we set $Q/M=1.1$ for absorption and $Q/M=1.1059$ for superradiance. These values have been selected from each region of the parameter space in Fig.~\ref{fig:4DParamSpace}.}
	\label{Fig:ACS_4d}
\end{figure}

Finally, the four regimes in the low-momentum limit of the ACS are compared in Fig.~\ref{Fig:ACS_4d}. We use similar parameters in all cases, modifying the charges of the black hole and the scalar field to probe the different regions of parameter space. We find that the differences between these regions stem mainly from the $\ell=0$ mode, as that is the relevant mode in the low-momentum regime. This is consistent with the right-hand panel of Fig.~\ref{Fig:ACSUnbAbs}.

\subsection{Five dimensions: Born--Infeld NED and Einstein--Gauss--Bonnet gravity}
\begin{figure}
	\centering
	\includegraphics[width=\textwidth]{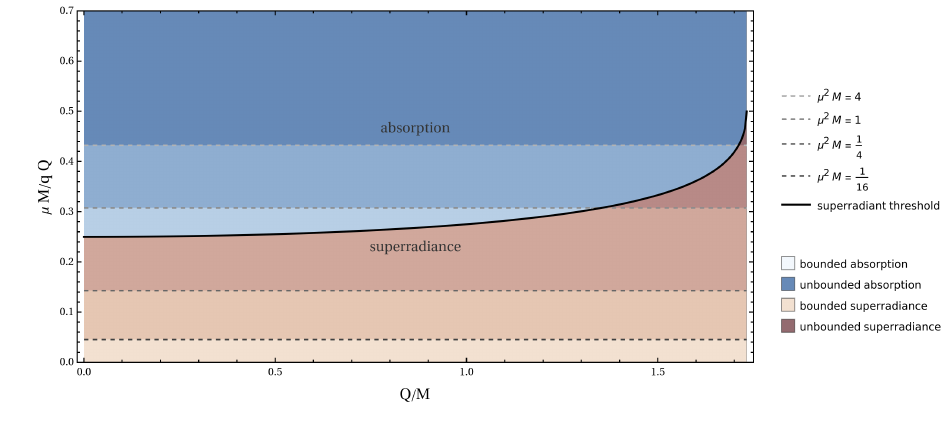}
	\caption{Parameter space for the five-dimensional Reissner--Nordstr\"om black hole. Each horizontal line corresponds to the bounded--unbounded separatrix for a given $\mu^2M$. For any fixed $y>0$, sufficiently small $\mu^2 M$ lies in the unbounded region. By contrast, for $\mu^2M\gg1$, the parameter space resembles the four-dimensional case, where the unbounded and superradiant thresholds only coincide in the extremal limit. Intermediate shades indicate that only some of the selected $\mu^2M$ cases are unbounded.}
	\label{fig:5dparamspaceRN}
\end{figure}

In five dimensions, the separatrix between bounded and unbounded regions is given by
\begin{equation}
	(\ell+1)^2+qQ\mu-2M\mu^2=\frac94,
\end{equation} as derived in Eq.~\ref{Eq:5dACSConditions}.
To represent this line in parameter space, we introduce the variables $x=Q/M$ and $y=\mu M/qQ$, so the threshold is given by the line
\begin{equation}
	y_{\mathrm{th}}=\frac{\mu^2 M}{2\mu^2 M+9/4-(\ell+1)^2}.\label{eq:yth}
\end{equation}
We therefore have different thresholds depending on $\mu^2M$ and $\ell$. Because the leading contribution at small $k$ comes from the $\ell=0$ term, we focus on it for our parameter-space analysis.
In Fig.~\ref{fig:5dparamspaceRN}, we represent the parameter space for the $\ell=0$ modes of the Reissner--Nordstr\"om solution for different values of $\mu^2M$. Unlike the four-dimensional case, unbounded superradiance may occur even for the Reissner--Nordstr\"om solution when the fields have low mass ($\mu^2M\ll 1$). By contrast, very massive modes ($\mu^2 M\to\infty$) do not exhibit unbounded superradiance in the classical case, as the bounded--unbounded and superradiant thresholds coincide only in the extremal case.

\begin{figure}
	\centering
	\includegraphics[width=.95\textwidth]{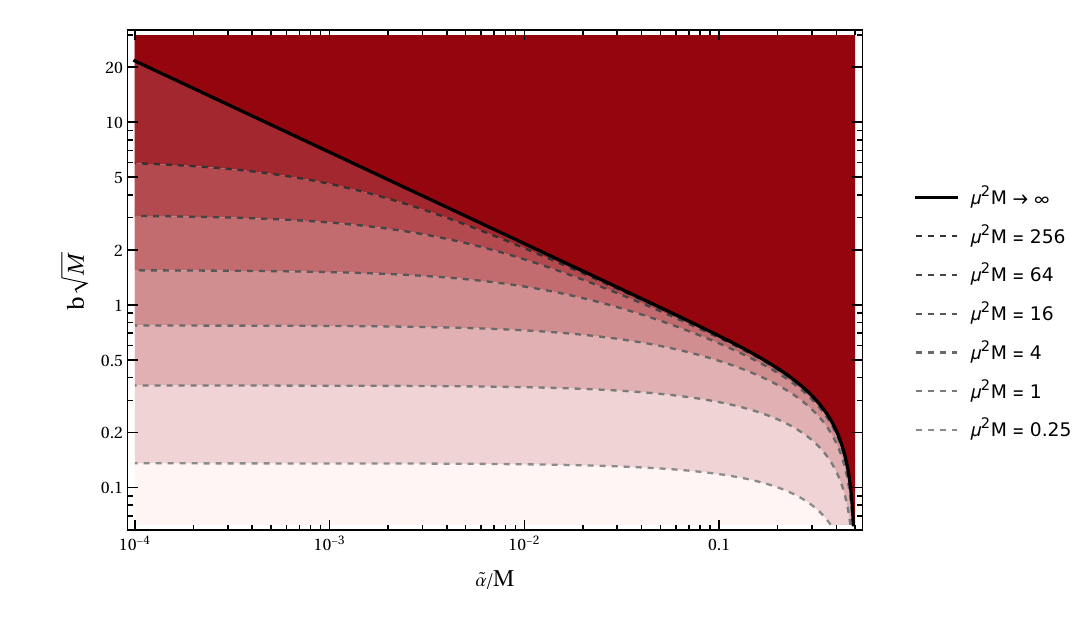}
	\caption{Parameter space of extremal five-dimensional EGB–BI black holes for the \(l=0\) case. Each curve satisfies \(M\Phi_{H,\rm ext}/Q_{\rm ext}=y_{\rm th}(\mu^2M)\). Above each curve, there exists a range of scalar charges satisfying \(y_{\rm th}<\mu M/(qQ)<M\Phi_{H,\rm ext}/Q_{\rm ext}\), and hence unbounded superradiance is possible. Darker shades indicate that this remains possible for increasingly massive fields.}
	\label{fig:5dparamspaceAlphaB}
\end{figure}

In five dimensions, we may introduce Gauss--Bonnet curvature corrections as well as Born--Infeld NED. These modifications change the superradiant threshold and may allow unbounded-superradiance regions even for very massive fields. For a given mass of the field $\mu^2 M$, the unbounded superradiant region is given by
\begin{equation}
	y_{\mathrm{th}}<y<\frac{M \Phi_{H,\mathrm{ext}}}{Q_{\mathrm{ext}}},
\end{equation}
where $y_{\mathrm{th}}$ was defined in Eq. \ref{eq:yth} and $\Phi_{H,\mathrm{ext}}$, $Q_{\mathrm{ext}}$ are the electrostatic potential and the BH charge in the extremal limit, which ultimately depend on $\Tilde\alpha$ and $b$. A parameter space of possible curvature and NED corrections can be established by checking whether unbounded superradiance is possible for a given scalar-field mass, as presented in Fig. \ref{fig:5dparamspaceAlphaB}.

\begin{figure}
	\centering
	\begin{tabular}{@{}c@{}c@{}}
		\includegraphics[width=0.5\textwidth]{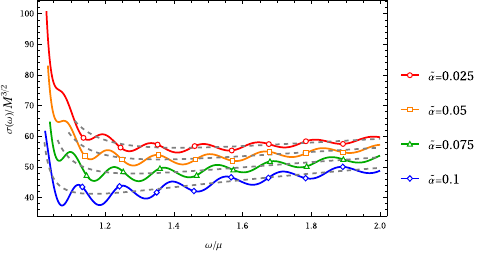}
		&
		\includegraphics[width=0.5\textwidth]{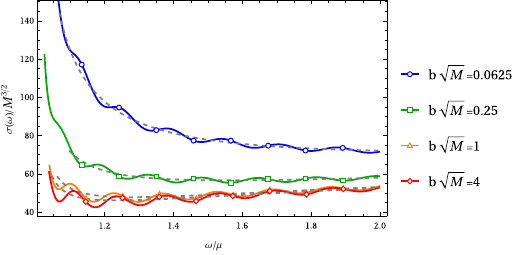}
	\end{tabular}
	\caption{Comparison of the ACS for different values of the EGB and BI coupling parameters in five dimensions. At fixed \(M,Q,\mu\), and \(q\), increasing \(\Tilde\alpha\) lowers the overall ACS envelope for the parameter range considered. Conversely, for \(qQ>0\), increasing the Born--Infeld nonlinearity by decreasing \(b\) tends to enhance the ACS by weakening the electromagnetic repulsion. The opposite effect is expected to take place for $qQ<0$.}
	\label{Fig:5dDiffAlphaB}
\end{figure}

To test how the EGB and BI coupling constants $\Tilde\alpha$ and $b$ affect the ACS, we consider an example within the unbounded absorption regime.
To isolate the effect of these parameters, we fix $\mu^2M=4$, $\mu M/qQ=0.5$ and $Q/M=1.3$. Then, we either fix $\Tilde{\alpha}/M=0.075$ and vary $b\sqrt{M}=\{0.0625,0.25,1,4\}$ or fix $b\sqrt{M}=1$ and vary $\Tilde{\alpha}/M=\{0.025, 0.05, 0.075, 0.1\}$. Both results are shown in Fig. \ref{Fig:5dDiffAlphaB}. As expected, increasing the effect of the Gauss--Bonnet term decreases the ACS, as the effect of the curvature is enhanced. On the other hand, decreasing $b$ makes the ACS higher in this case, as the electrostatic potential is reduced with respect to the Maxwell case, and so is its repulsive action. If one considers the $qQ<0$ case, however, the electrostatic interaction would be attractive, and BI NED would lower the ACS.

\begin{figure}
	\centering
	\includegraphics[width=.8\textwidth]{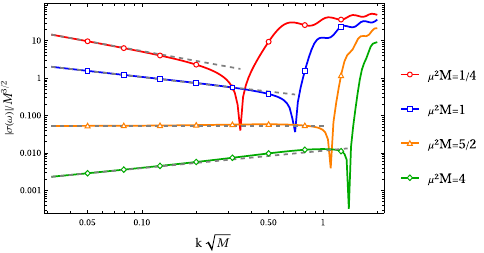}
	\caption{Power-law behaviour of the five-dimensional ACS in the low-momentum regime. The dashed lines show the predicted values from Eq. \ref{Eq:powelaw2}, with their normalisations fixed by matching to the numerical curves. The $\mu^2M=5/2$ case corresponds to $\gamma=0$, for which the ACS approaches a finite constant as $k\to0$.}
	\label{Fig:5dPowerLaw}
\end{figure}

Lastly, as derived in Eq. \ref{Eq:ACSPL5d}, the ACS is expected to follow a power law in $k=\sqrt{\omega^2-\mu^2}$ in the low-momentum limit in five dimensions,
\begin{equation}
	|\sigma(k)|\sim \Lambda k^{\gamma},\label{Eq:powelaw1}
\end{equation}
where $\Lambda$ is a constant and
\begin{equation}
	\gamma=2\Re\left(\sqrt{1+qQ\mu-2M\mu^2}\right)-3.\label{Eq:powerlawGamma}
\end{equation}
To test this result, we plot the ACS against $k$ on a log-log scale. We have fixed $\Tilde\alpha/M=0.1$, $b\sqrt M=1$, $Q/M=1.5$, and $\mu M/qQ=0.4$. Substituting these values into Eq. \ref{Eq:powerlawGamma}, we get
\begin{equation}
	\gamma=2\sqrt{1+\frac{\mu^2M}{2}}-3,\label{Eq:powelaw2}
\end{equation}
for our particular case.
The power law behaviour is observed in Fig. \ref{Fig:5dPowerLaw} for different values of $\mu^2M$.

\subsection{Six dimensions and higher}
In this case, the ACS is always unbounded, as shown in Eq. \ref{Eq:ACSPL6d}. Each partial contribution scales as
\begin{equation}
	\sigma_\ell\sim
	\text{sign}(\omega-q\Phi_H)
	k^{2\ell-1}.\label{Eq:PowerLawd6}
\end{equation}
The $\ell=0$ mode is therefore the main contribution in the low-momentum limit, with $\ell>0$ modes tending to zero. The only two regimes in this case are unbounded superradiance and unbounded absorption, whose separatrix is the superradiant threshold.

\begin{figure}
	\centering
	\begin{tabular}{@{}c@{}c@{}}
		\includegraphics[width=0.5\textwidth]{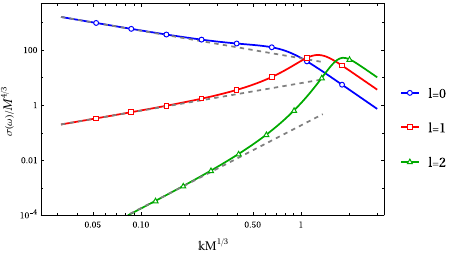}
		&
		\includegraphics[width=0.5\textwidth]{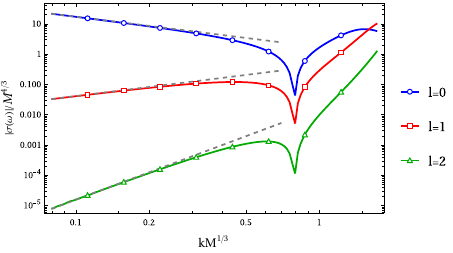}
	\end{tabular}
	\caption{Power-law behaviour of each partial ACS contribution in six dimensions. We have set $Q=1.5M$, $b\sqrt[3]{M}=0.5$, $\Tilde{\alpha}/ M^{2/3}=0.1$, $\mu^3M=1$ for both cases. For absorption (left), $\mu M/qQ=0.5$; for superradiance (right), $\mu M/qQ=0.15$. The dashed lines give the expected power-law behaviour, as given in Eq. \ref{Eq:PowerLawd6}.}
	\label{Fig:6d_PowerLaw}
\end{figure}

As an example in six dimensions, the partial ACS for different $\ell$ is shown in a log-log plot in Fig. \ref{Fig:6d_PowerLaw}. We show one example of absorption and one of superradiance. The low-momentum behaviour is as expected, with the $\ell=0$ term dominating in the low-momentum limit, diverging as $k^{-1}$.

\section{Conclusions}\label{sec6}

In this work, we investigated the scattering of a charged, massive scalar field by static, spherically symmetric black holes in Einstein--Gauss--Bonnet gravity coupled to Born--Infeld electrodynamics. These solutions provide a string-inspired modification of the higher-dimensional Reissner--Nordstr\"om geometry and allow higher-curvature and nonlinear-electromagnetic effects to be studied within a common framework. Working in the test-field approximation, we solved the charged Klein--Gordon equation using near-horizon Frobenius expansions and large-radius asymptotic expansions. The reflection and transmission amplitudes were extracted through Wronskian relations, from which we obtained the absorption cross section. As consistency checks, the numerical results were compared with the geometric capture cross section at high frequencies and with the universal horizon-area limit for a massless, uncharged scalar field at low frequencies.

Our main result is that the low-momentum behaviour of the absorption cross section depends qualitatively on the spacetime dimension. In the limit
\begin{equation}
	k=\sqrt{\omega^2-\mu^2}\longrightarrow0,
\end{equation}
the sign of the cross section is determined by the near-horizon superradiant condition,
\begin{equation}
	\mu<q\Phi_H,
\end{equation}
whereas its bounded or unbounded character is controlled by the long-range tail of the effective potential. The near-horizon and far-field regions therefore play distinct roles: the horizon determines whether the limiting process corresponds to absorption or superradiance, while the asymptotic potential determines how rapidly the transmission probability vanishes as the momentum approaches zero. Since the Gauss--Bonnet and Born--Infeld modifications do not alter the leading Coulomb and Newtonian far-field tails, they leave the bounded--unbounded separatrices unchanged. They can nevertheless change whether the unbounded region overlaps the superradiant regime by modifying the horizon potential, the event-horizon radius, and the extremal domain of the black-hole solutions.

In four dimensions, the leading far-field interaction is Coulombic. When
\begin{equation}
	qQ>\mu M,
\end{equation}
an asymptotic repulsive barrier suppresses transmission exponentially as $k\to0$, and the absorption cross section remains bounded. When $qQ<\mu M$, this barrier is absent and the cross section is generically unbounded. For the Reissner--Nordstr\"om black hole, the conditions for an unbounded cross section and for superradiance are incompatible, with their boundaries meeting only in the extremal limit. Born--Infeld electrodynamics changes both the horizon electrostatic potential and the extremal charge, opening a narrow near-extremal region in which the cross section diverges from below.

In five dimensions, the leading far-field contribution is instead an inverse-square potential.
The partial absorption cross section behaves, for real $\nu$, as
\begin{equation}
	\sigma_\ell\sim
	\operatorname{sign}(\omega-q\Phi_H)
	k^{2\nu-3},
\end{equation}
where $\nu$ was obtained in Eq.~\ref{Eq:DefNu}.
The cross section is consequently unbounded for $\nu<3/2$, approaches a finite constant for $\nu=3/2$, and vanishes for $\nu>3/2$. When $\nu^2<0$, there is no real inverse-square barrier and the corresponding mode is also expected generically to remain in the unbounded class. The numerical results reproduce these power laws, including the finite limiting behaviour on the bounded--unbounded separatrix, and confirm that the $\ell=0$ term provides the dominant contribution in the low-momentum regime.

Unlike in four dimensions, five-dimensional Reissner--Nordstr\"om black holes may already exhibit unbounded superradiance for sufficiently light scalar fields. The Gauss--Bonnet and Born--Infeld modifications shift the superradiant threshold and enlarge the part of parameter space in which it overlaps the unbounded-cross-section region, allowing unbounded superradiance to persist for heavier fields. For the configurations considered, increasing the Gauss--Bonnet coupling lowers the overall cross-section envelope. For $qQ>0$, increasing the Born--Infeld nonlinearity by decreasing $b$ enhances the cross section by weakening the repulsive electrostatic interaction; the opposite tendency is expected when $qQ<0$.

In dimensions $d\geq6$, the low-momentum scaling takes the universal form
\begin{equation}
	\sigma_\ell\sim
	\operatorname{sign}(\omega-q\Phi_H)
	k^{2\ell-1}.
\end{equation}
The $\ell=0$ contribution therefore diverges as $1/k$, while every mode with $\ell\geq1$ vanishes in the same limit. Away from the exact superradiant threshold, the total cross section is thus generically unbounded and is completely dominated by the $\ell=0$ mode. Its sign distinguishes unbounded absorption from unbounded superradiance.

These results demonstrate that unbounded superradiance is not restricted to regular black-hole geometries and can also arise from string-inspired modifications to gravity and electrodynamics. The divergence refers to the absorption cross section of an ideal monochromatic plane wave in the zero-momentum limit. It does not imply a divergent amplification factor or unlimited energy extraction by a finite incident wave packet. A natural continuation of this work would be to study the scattering of finite wave packets in the time domain, including the effects of backreaction, and to extend the analysis to rotating backgrounds and perturbing fields of different spin. Such studies would clarify how the threshold divergences identified here manifest themselves in physically localised scattering processes.

\begin{acknowledgments}
This work has been supported by Instituto de Telecomunicações through the project 2024.04456.CERN and the grant UID/50008/2025 – Instituto de Telecomunicações, with DOI 10.54499/UID/50008/2025. We thank Richard Brito for helpful discussions and assistance with the numerical implementation. We also thank Jorge Rocha for fruitful discussions.
\end{acknowledgments}

\bibliography{references.bib}

\end{document}